\documentclass{article}
\usepackage{spconf,amsmath,graphicx,booktabs,url}
\usepackage[section]{placeins}

\title{POST-HOC FX REGISTRATION AND RENDERED VERIFICATION FOR AUDIO EFFECT TRANSFER}

\name{Xinlu Liu, Huibin Lin, Zhenhai Yan}
\address{Galaxy Audio Effect Team, Tencent Music Entertainment}

\begin{document}
\ninept
\maketitle

\begin{abstract}
Audio effect transfer aims to reproduce the processing of a reference recording
on new audio using an executable effect chain. A key challenge is to find executable effect chains that reproduce the target
processing in audio. Existing methods either predict settings directly or
optimize them per query. We introduce post-hoc FX registration,
which keeps the effect encoder and processor library fixed and learns a
lightweight head mapping effect representations to executable candidates.
Candidates are rendered and verified by the frozen encoder, requiring neither
query-time parameter optimization nor renderer gradients. We also introduce CounterFX-200, an adjacent-window benchmark with an exact
audio target that enables direct comparison of effect representations on the
same rendered candidate pool, without requiring effect normalization. With only 16 proposed effect-chain settings, the method matches 512-sample
random search when topology is known and outperforms it when topology is hidden. 
It also outperforms CMA-ES in audio matching while reducing inference time. A listening study supports
the perceptual relevance of the metric. Overall, post-hoc registration enables fast and accurate effect transfer.
Audio examples and supplementary results are available on the project page.
\footnote{%
  \begingroup
  \urlstyle{same}%
  \url{https://meteroad.github.io/posthoc-fx-registration/}%
  \endgroup
}
\end{abstract}


\section{Introduction}
\label{sec:intro}

Audio effects shape the dynamics, frequency balance, space, and timbre of a
recording through ordered processor chains
\cite{wilmering2020history,steinmetz2021automix}. In practice, users often specify a desired sound by providing a reference
recording rather than an effect chain and its parameter settings
\cite{vanka2024references}. 
We consider reference-guided effect transfer: given a source signal and a
processed reference, the goal is to recover an executable effect chain that
reproduces the reference processing on the source.
This raises two practical questions: how to obtain executable effect settings,
and how to evaluate the transferred audio when no exact processed target is
available for comparison.

One approach is direct prediction. Earlier work estimated
controls for individual processors such as compressors and equalizers
\cite{sheng2019compressor,mimilakis2020oneshot}, while later systems extended
this idea to broader effect control and mixing-style transfer
\cite{ramirez2021blackbox,steinmetz2022styletransfer,vanka2024diffmst}, blind processing-graph
estimation \cite{lee2023blindgraph}, and variable-length chains via autoregressive
prediction or tool calling \cite{cheng2026stemfx,doh2026llm2fxtools}.
Direct prediction is efficient for fixed processor sets and parameterizations, but becomes harder when effect identity, chain length, order, and continuous controls must be inferred jointly.

Inference-time optimization (ITO) keeps rendering in the loop by optimizing
processor settings separately for each query. ST-ITO performs gradient-free
search over effect chains using AFx-Rep \cite{steinmetz2024stito}, while
Fx-Encoder++ uses optimization-based parameter matching with its learned
representation \cite{yeh2025fxencoderpp}. Related approaches have also been
explored for text-guided effect control \cite{chu2025text2fx,ki2026fxsearcher},
vocal effect transfer \cite{yu2025gaussianprior}, and mastering
\cite{koo2025itomaster}. These methods retain rendered feedback, but require repeated per-query
optimization, increasing online inference cost.

Recent work has learned representations sensitive to audio effects rather than
mainly musical content. FX-Encoder, AFx-Rep, and Fx-Encoder++ capture
production-related characteristics
\cite{koo2023mixingstyle,steinmetz2024stito,yeh2025fxencoderpp}. Open-Amp uses
synthetic data to train guitar-effect representations \cite{wright2025openamp}. RelFx further
represents the processing change between an ordered pair of signals without
requiring a neutral reference \cite{liu2026relfx}. Its inputs may already
contain processing and need not be identical musical segments. Lee et al.
evaluate audio-transformation representations using frozen-embedding probes
and optimization-based style transfer \cite{lee2026designspace}.

We instead use post-hoc FX registration to form a small executable candidate
set from head predictions and retain rendered verification without per-query
optimization or renderer gradients. We apply the same procedure to RelFx,
Fx-Encoder++, and AFx-Rep to separately evaluate candidate generation and ranking.

A second difficulty is evaluation. Fx-Encoder++\cite{yeh2025fxencoderpp} evaluates effect matching
with clean/reference/target triplets, but this assumes access to an
effect-neutral starting point. Natural references may already contain unknown
processing. We therefore introduce an adjacent-window counterfactual benchmark
for controlled added-processing transfer. The same processing is applied to
two contiguous, non-overlapping windows: the system observes the source and
processed reference, while the processed source is retained as an exactly
reachable same-content target.

Our contributions are threefold.
First, we introduce post-hoc FX registration, which maps frozen effect
representations to executable effect-chain proposals and selects among their
rendered outputs with the frozen encoder, avoiding per-query optimization.
Second, we introduce CounterFX-200, an exact-target benchmark that does not
rely on effect normalization and enables fixed-pool comparison of effect
representations.
Third, our experiments separate candidate generation from candidate ranking,
showing that a small learned proposal set can match or outperform much larger
random searches, while ranking remains an important bottleneck.

\section{Method}
\label{sec:method}

\subsection{Problem formulation}

Post-hoc FX registration learns a lightweight head mapping frozen effect
representations to executable settings in a fixed processor library
\(\mathcal L\). Trained offline on rendered audio, it proposes candidates that
are rendered and ranked by the frozen encoder at inference.

Let \(R(x,c,\theta)\) denote applying chain \(c\) with controls \(\theta\) to
audio \(x\). For the main RelFx system, the source and processed reference
define a target relation embedding
\[
\mathbf z_t =
f_{\mathrm{rel}}(A_{\mathrm{src}},B_{\mathrm{ref}}).
\]
For a candidate chain \((c_i,\theta_i)\), we first render
\[
\mathbf y_i =
R(A_{\mathrm{src}},c_i,\theta_i),
\]
and encode the processing change it produces as
\[
\mathbf z_i =
f_{\mathrm{rel}}(A_{\mathrm{src}},\mathbf y_i).
\]
Candidates are ranked by similarity to \(\mathbf z_t\), targeting the
processing change rather than the generating chain, since different chains
and settings can produce similar audio.

\subsection{Offline FX registration}

To register the processor library, we sample a chain
\((c,\theta_{\mathrm{fx}})\), apply it to clip \(A'\), and use an adjacent,
non-overlapping clip \(A\) from the same recording as context, following
the RelFx pairing scheme \cite{liu2026relfx}. The frozen RelFx encoder gives
\[
\mathbf z =
f_{\mathrm{rel}}\!\left(A,R(A',c,\theta_{\mathrm{fx}})\right).
\]
For single-input encoders, we instead use
\(\mathbf z=E(R(A',c,\theta_{\mathrm{fx}}))\).
Because the sampled chain is known, a lightweight registration head can be
trained to predict effect use, order, and continuous parameter centers:
\begin{equation}
(\hat{\mathbf p},\hat{\mathbf o},\hat{\boldsymbol\mu})
= g_\phi(\mathbf z).
\end{equation}
Here \(\hat{\mathbf p}\) gives effect-use scores, \(\hat{\mathbf o}\) gives
slot-wise order distributions with a stop class, and
\(\hat{\boldsymbol\mu}\) gives normalized parameter centers.

Only \(g_\phi\) is trained:
\begin{equation}
\mathcal L_{\mathrm{reg}}
=
\lambda_u\mathcal L_{\mathrm{BCE}}
+\lambda_o\mathcal L_{\mathrm{CE}}
+\lambda_\theta\mathcal L_{\mathrm{MSE}}.
\end{equation}
Inactive effects have zero effect-use target, while active effects use a
parameter-based soft strength target so that near-neutral settings are not
treated as strongly active. Parameter loss is applied only to active effects.
These losses train the proposal head; final selection is determined by
rendered verification.

The frozen RelFx backbone provides an L2-normalized 2048-D fused representation.
The registration MLP has two hidden layers and predicts eight effect-use
scores, four slot-wise order distributions, and 22 normalized parameter centers.

\begin{figure}[t]
\centering
\includegraphics[width=\columnwidth,height=0.4696\columnwidth,keepaspectratio]{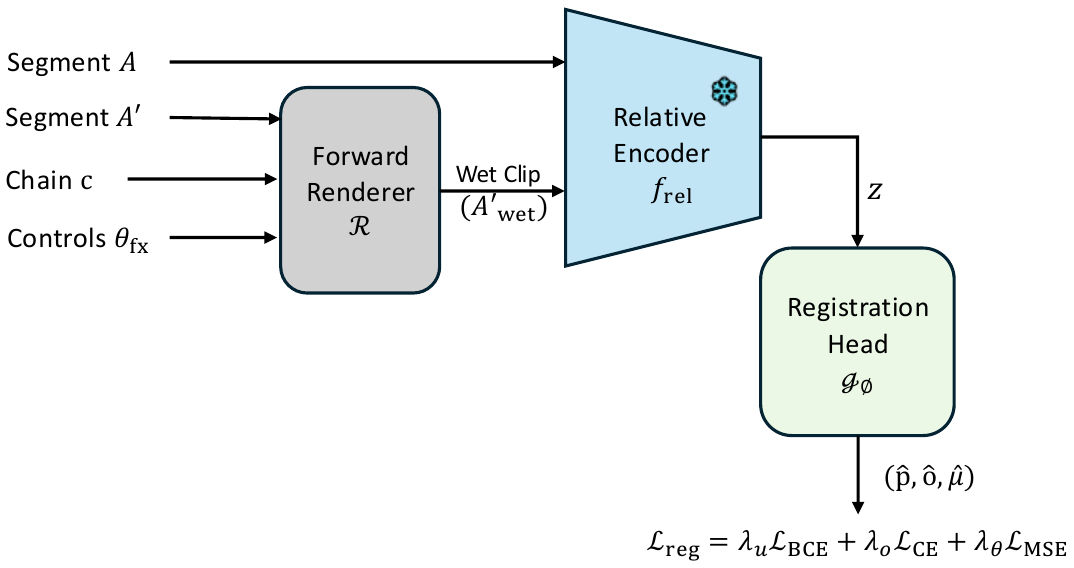}
\caption{Offline FX registration. A sampled effect chain is applied to
clip $A'$, while clip $A$ provides context. The frozen relative encoder produces
$\mathbf z$, and only the registration head $g_\phi$ is trained to predict
effect use, order, and normalized parameter centers.}
\label{fig:offline_registration}
\end{figure}

\subsection{Propose, render, and verify}

\noindent\textbf{Proposal.}
At inference, \(g_\phi(\mathbf z_t)\) is evaluated once. The first candidate
uses the predicted normalized center,
\(\tilde{\boldsymbol\theta}_1=\hat{\boldsymbol\mu}\).
The remaining candidates perturb it in normalized parameter space:
\begin{equation}
\tilde{\boldsymbol\theta}_i
=
\sigma\!\left(
\operatorname{logit}(\hat{\boldsymbol\mu})
+\tau_i\boldsymbol\epsilon_i
\right),\quad
\boldsymbol\epsilon_i\sim\mathcal N(\mathbf 0,\mathbf I),
\end{equation}
where \(i>1\) and \(\tau_i\) is sampled log-uniformly.
Active coordinates are mapped through the fixed processor ranges to physical
controls \(\theta_{\mathrm{fx},i}\) before rendering.

For known topology, all candidates use the supplied chain. For hidden topology,
chains are sampled slot by slot without replacement. At slot \(k\), the stop
probability is \(\hat o_{k,0}\). Conditional on continuing, each remaining effect
\(e\in\mathcal A_k\) is sampled with probability
\begin{equation}
P_k(e \mid \mathrm{continue}) \propto
\hat o_{k,e}
\left(\beta_0+\beta_h\sqrt{\hat p_e}+\beta_\pi\pi_e\right),
\end{equation}
where \(\mathcal A_k\) is the set of remaining effects, \(\pi_e\) is the
library prior, and \(\beta_0,\beta_h,\beta_\pi\) are fixed weights. The stop
option is masked before the minimum chain length. One deterministic candidate
takes the most probable choice at each slot; the others are sampled from the
same distribution.

\noindent\textbf{Rendering and verification.}
Each candidate is rendered and scored by the frozen encoder:
\begin{equation}
\begin{aligned}
\mathbf y_i &= R(A_{\mathrm{src}},c_i,\theta_{\mathrm{fx},i}),\\
i^* &= \arg\max_i
\operatorname{cosine}\!\left(
f_{\mathrm{rel}}(A_{\mathrm{src}},\mathbf y_i),\mathbf z_t
\right),\qquad
\mathbf y^*=\mathbf y_{i^*}.
\end{aligned}
\end{equation}
For Fx-Encoder++ and AFx-Rep, the same procedure instead compares
\(E(\mathbf y_i)\) with \(E(B_{\mathrm{ref}})\).
Invalid or clipped outputs are replaced until \(N\) valid candidates are
scored. No query-time parameter update or renderer gradient is required.

\begin{figure}[t]
\centering
\includegraphics[width=\columnwidth,height=0.5256\columnwidth,keepaspectratio]{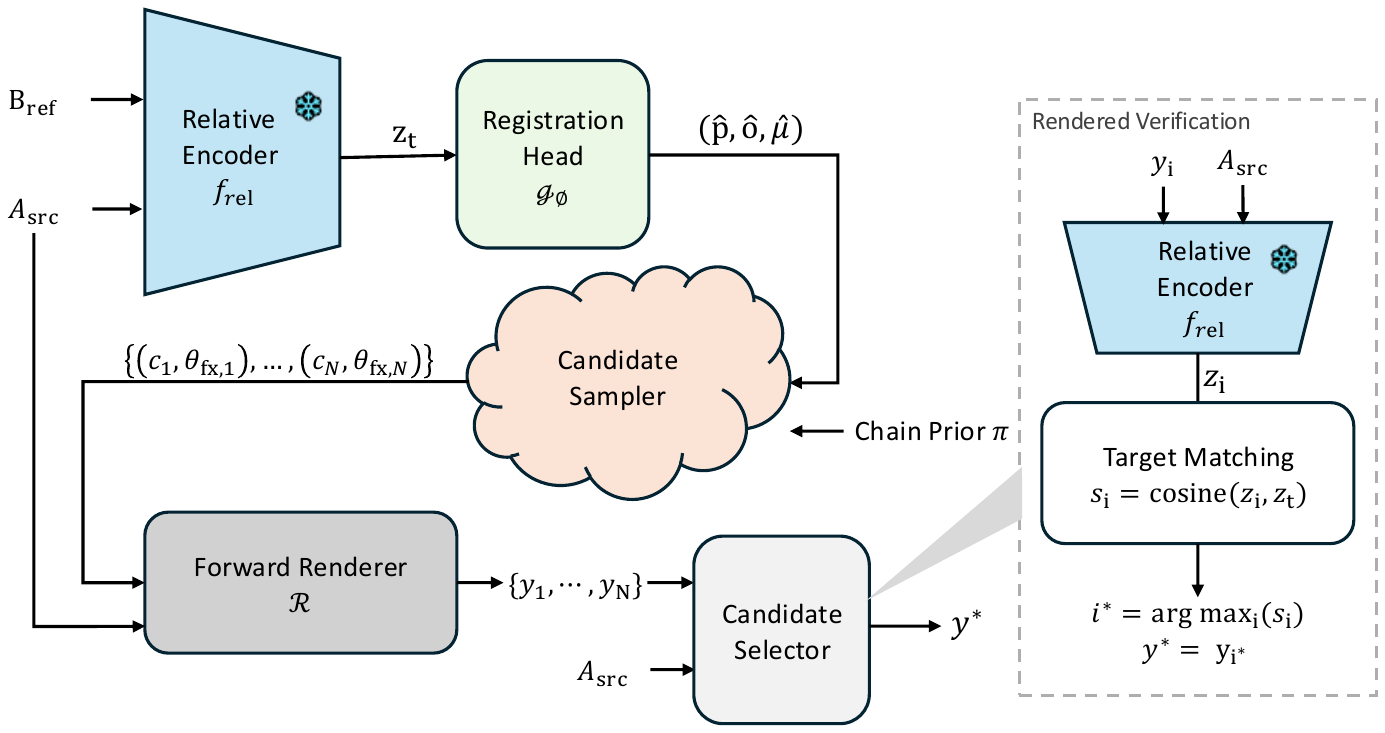}
\caption{Fixed-budget inference. The registration head guides candidate
generation, and the frozen relative encoder ranks the rendered candidates by
their processing-change similarity to the reference.}
\label{fig:online_inference}
\end{figure}

\section{Counterfactual Evaluation for FX Transfer}
\label{sec:benchmark}

Fx-Encoder++ evaluates effect matching with
clean/\allowbreak reference/\allowbreak target
triplets \cite{yeh2025fxencoderpp}. \textbf{CounterFX-200} retains the
recording's existing processing without requiring an effect-neutral starting
point and supports fixed-pool analysis of representation-based ranking.
A separate same-content normalization audit finds that Fx-Normalization
\cite{martinez2022fxnorm} largely removes gain differences but does not
consistently remove compression-induced differences.\footnotemark[1]

The benchmark comprises 200 license-filtered excerpts from the official
FMA-small test split. FMA-small contains 8,000 30-s music excerpts balanced
across eight genres \cite{defferrard2017fma}. Each item uses two contiguous,
non-overlapping 10-s windows \(A\) and \(B\), normalized to $-20$ LUFS.
Targets are rendered with a Spotify Pedalboard backend.\footnote{%
  \begingroup
  \urlstyle{same}%
  \url{https://github.com/spotify/pedalboard}%
  \endgroup
}
Each target chain contains one to four of eight
registered processors---high-pass, low-pass, peak EQ, compressor, distortion,
chorus, delay, and reverb---with 22 continuous controls. For a sampled chain
\((c_t,\theta_t)\), we construct
\begin{align}
A_{\mathrm{source}} &= A,\\
B_{\mathrm{ref}} &= R(B,c_t,\theta_t),\\
A_{\mathrm{target}} &= R(A,c_t,\theta_t).
\end{align}
The system receives only \(A_{\mathrm{source}}\) and \(B_{\mathrm{ref}}\);
\(B\) is withheld, while \(A_{\mathrm{target}}\) is an exactly reachable
same-content evaluation target within the registered library.
This construction shares the full-reference evaluation principle used in
image retouching transfer \cite{elezabi2026inretouch}. The protocol evaluates
controlled added-processing transfer rather than arbitrary natural
cross-recording transfer. Different chains may produce similar audio, so
evaluation concerns the resulting sound rather than exact recovery of the
generating chain.

Output error is the three-resolution STFT distance \(L_d\) used by
Fx-Encoder++ \cite{yeh2025fxencoderpp}, following its \texttt{auraloss}
configuration \cite{steinmetz2020auraloss}.
To exclude weak target processing, we retain only items with
\(\min\{L_d(A,A_{\mathrm{target}}),L_d(B,B_{\mathrm{ref}})\}\geq0.8\)
before model evaluation.
For a fixed candidate pool, selected \(L_d\) is the error of the verifier's
choice and oracle \(L_d\) is the lowest available error. Oracle \(L_d\)
reflects candidate coverage, while the selected--oracle gap reflects verifier
ranking error. In known topology, effect identities and order are given but
controls remain hidden; in hidden topology, chain length, effect identity,
order, and controls are all hidden.
\section{Experiments}
\label{sec:experiments}

\subsection{Registration and comparison setup}

\noindent\textbf{Registration.}
We use 11,987 audio files: 2,585 separated-source files from MoisesDB
\cite{pereira2023moisesdb} and 9,402 files from an internal dataset, including
4,996 full-length stereo tracks with structural annotations and 4,406
additional music recordings. We use an 85/15 split by song identity.
Registration examples use adjacent, non-overlapping clips from the same
structural section when annotations are available, and adjacent,
non-overlapping clips from the same recording otherwise. Registration training and hidden-topology inference use the same chain-sampling
prior over one to four effects and four fixed order templates. Full effect
priors, parameter ranges, and sampling rules are provided in the benchmark
specification.

For each encoder, we train a separate registration head with two hidden layers
of 512 units and dropout 0.1. Each head is trained for 3,000
AdamW \cite{loshchilov2019adamw} steps with learning rate $3\times10^{-4}$, weight decay $10^{-4}$, and
$(\lambda_u,\lambda_o,\lambda_\theta)=(1,0.25,1)$. The checkpoint with the
lowest composite validation score is selected. At inference,
$(\tau_{\min},\tau_{\max})=(0.08,2.5)$ and
$(\beta_0,\beta_h,\beta_\pi)=(0.10,0.62,0.28)$.

\noindent\textbf{Comparison protocol.}
Our experiments separately evaluate verifier ranking on shared candidates,
proposal efficiency, perceptual agreement, and query-time cost.
\emph{Global random} does not use the registration head: it samples controls
for the supplied chain with known
topology, or chain length, effect identity, order, and controls from the
library prior with hidden topology. \emph{Head-centered} proposals perturb predicted
parameter centers; hidden-topology sampling also uses predicted effect-use
and order scores. Head@1 scores a single valid proposal: the predicted center
when valid, otherwise the first valid head-centered sample; no multi-candidate
ranking is performed.

To compare verifier quality alone, all encoders rank the same global-random
candidate pool. RelFx compares
\(f_{\mathrm{rel}}(A_{\mathrm{source}},B_{\mathrm{ref}})\) with
\(f_{\mathrm{rel}}(A_{\mathrm{source}},\mathbf y_i)\), while Fx-Encoder++ and
AFx-Rep compare \(E(B_{\mathrm{ref}})\) with \(E(\mathbf y_i)\); AFx-Rep uses
its normalized mid embedding. To compare complete systems, each encoder
generates and ranks its own head-centered pool. All systems use the same
targets, renderer, and random seeds. CMA-ES \cite{hansen2001cmaes} uses the
RelFx verifier and renderer-call budgets. Both topologies initialize
normalized control means at 0.5. With hidden topology, continuous activation
and order keys are decoded into 1--4-effect chains; they are initialized from
effect priors and the first order template.

\noindent\textbf{Metrics and statistics.}
In Table~\ref{tab:main_comparison}, $N$ denotes the number of valid candidates
scored. FX-set F1 is computed between the unordered effect sets of the selected
and target chains, ignoring order and continuous parameters. Unless stated
otherwise, 95\% confidence intervals use 20,000 paired item-level bootstrap
resamples.

\subsection{Audio matching results}

\begin{table*}[!t]
\centering
\caption{Candidate-pool results on CounterFX-200. We report mean $L_d$
($\downarrow$) and hidden-topology FX-set F1 ($\uparrow$). Random rows share
the same candidate pool across verifiers, whereas head-centered pools are
encoder-specific. Oracle denotes the lowest-$L_d$ candidate in each pool.}

\label{tab:main_comparison}
\footnotesize
\setlength{\tabcolsep}{4pt}
\begin{tabular}{llrrrrrr}
\toprule
Verifier & Proposal & $N$ &
\multicolumn{2}{c}{Known topology} &
\multicolumn{3}{c}{Hidden topology} \\
\cmidrule(lr){4-5}\cmidrule(lr){6-8}
 & & & Selected & Oracle & Selected & Oracle & FX-set F1 \\
\midrule
\multicolumn{8}{l}{\emph{Shared global-random pool (verifier comparison)}} \\
RelFx & Global random & 512 & 0.770 & 0.540 & 1.034 & 0.676 & 0.657 \\
Fx-Encoder++ & Global random & 512 & 0.866 & 0.540 & 1.088 & 0.676 & 0.633 \\
AFx-Rep & Global random & 512 & 1.080 & 0.540 & 1.667 & 0.676 & 0.676 \\
\midrule
\multicolumn{8}{l}{\emph{Encoder-specific proposals (complete systems)}} \\
RelFx & Head@1 & 1 & 0.832 & 0.832 & 0.946 & 0.946 & 0.698 \\
RelFx & Head-centered & 16 & 0.769 & 0.673 & 0.888 & 0.710 & 0.701 \\
RelFx & Head-centered & 512 & \textbf{0.708} & \textbf{0.510} &
\textbf{0.865} & \textbf{0.552} & 0.725 \\
Fx-Encoder++ & Head-centered & 512 & 0.836 & 0.556 & 1.076 & 0.643 & 0.654 \\
AFx-Rep & Head-centered & 512 & 0.985 & 0.548 & 1.304 & 0.625 &
\textbf{0.736} \\
\bottomrule
\end{tabular}
\end{table*}

\begin{figure}[t]
\centering
\includegraphics[width=\columnwidth]{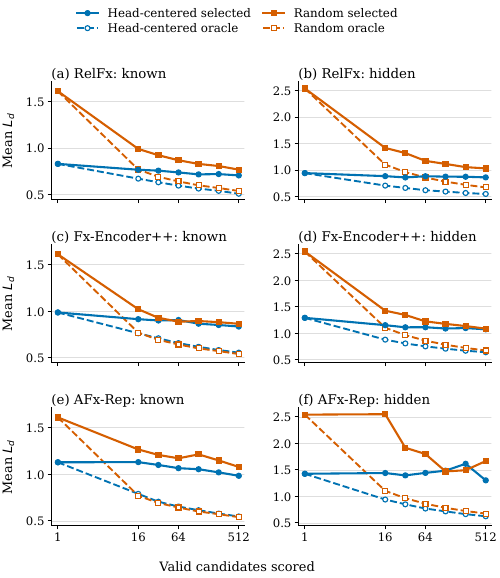}
\caption{Candidate scaling for three frozen encoders with known (left) and
hidden (right) topology. Solid lines show the candidates selected by each
verifier, and dashed lines show the best available candidate in the same pool
(oracle). The selected--oracle gap reflects verifier ranking error.}
\label{fig:budget_curves}
\end{figure}

\noindent\textbf{Verifier quality on shared candidates.}
On shared global-random pools, differences in selected $L_d$ reflect verifier
ranking alone. RelFx gives the lowest selected error in both topology settings.
Nonzero selected--oracle gaps show that verifiers do not always select the
lowest-error candidate available.

\noindent\textbf{Proposal efficiency.}
With known topology, RelFx Head@16 reaches $L_d=0.769$, improving on
Head@1 (0.832) and Random@16 (0.992), and matching Random@512 (0.770)
with 32$\times$ fewer candidates. With hidden topology, Head@16 reaches
0.888, better than Head@1 (0.946), Random@16 (1.421), and Random@512
(1.034). For AFx-Rep, however, Head@16 lowers oracle but not mean selected
error relative to Head@1: better candidate coverage need not improve selection.

\noindent\textbf{Comparison with CMA-ES.}
With RelFx as verifier, Head@512 reaches $L_d=0.708$ with known
topology, compared with 0.756 for CMA-ES@512
($\Delta=-0.049$, 95\% CI $[-0.069,-0.029]$).
With hidden topology, CMA-ES reaches its best mean $L_d=0.918$ at 2,048
renderer calls, while Head@512 reaches 0.865 with 512 candidates.
Increasing the CMA-ES budget further improves the RelFx cosine score but not
$L_d$, showing that a better verifier score does not always mean a better audio
match. Separately, low output error does not imply exact topology recovery:
Head@512 matches the target effect identities and order in only 14.0\% of cases.

\subsection{Perceptual evaluation}

To examine whether $L_d$ agrees with perceived effect similarity, 28 listeners
rated six four-candidate panels each on a five-point scale, with three known-
and three hidden-topology panels. Each panel presented four of the seven
conditions in Table~\ref{tab:listening} under an incomplete-block assignment,
with the exact target and source as blind positive and negative controls.
Known- and hidden-topology panels used disjoint items; we pool their ratings
for analysis.

Across 672 ratings, the Spearman correlation between score and $-L_d$ was
0.429. After removing the target and source controls, the correlation remained
0.357 over 479 system ratings. Listener-level bootstrap gave 95\% confidence
intervals of [0.328, 0.525] and [0.255, 0.452], respectively, showing a stable
moderate association between lower $L_d$ and higher perceived similarity.

Together with the exactly reachable targets, these listening results provide
perceptual support for CounterFX-200 as a controlled benchmark for effect transfer.

\begin{table}[t]
\centering
\caption{Five-point listening study: 28 listeners, 168 panels, and 672 ratings.
Values are pooled means ($\uparrow$); $n$ is the number of ratings under the
incomplete-block assignment.}
\label{tab:listening}
\footnotesize
\setlength{\tabcolsep}{5pt}
\begin{tabular}{lrr}
\toprule
Condition & Mean & $n$ \\
\midrule
Exact target     & 4.01 & 96 \\
Head@512         & 3.57 & 93 \\
Head@16          & 3.47 & 89 \\
CMA-ES@512       & 3.39 & 98 \\
Random@512       & 3.38 & 100 \\
Head@1           & 3.30 & 99 \\
Source           & 2.32 & 97 \\
\bottomrule
\end{tabular}
\end{table}

\subsection{Matched runtime}

We measure end-to-end query-time inference on 12 CounterFX-200 items balanced
across chain lengths 1--4. Timing includes target encoding, proposal generation,
rendering, candidate encoding, and final selection.

On a single L20, Head@16 takes 0.99~s with known topology and 1.83~s with
hidden topology. Random@512 and CMA-ES@512 require roughly 23--44~s, making
Head@16 21--24$\times$ faster.

On an eight-thread AMD EPYC 9K84 CPU, Head@16 takes about 3.1~s for a 10-s
query, corresponding to an offline real-time factor of 0.31, while Head@512
takes about 109~s. The registration head itself takes only 0.8~ms on CPU,
showing that rendering and candidate encoding dominate runtime at larger
budgets. CPU and GPU timings use different renderer implementations.

\noindent\textbf{Limitations.}
The current system is limited to a fixed registered processor library, and
final performance depends on the frozen verifier. CounterFX-200 evaluates
controlled same-recording transfer, while natural cross-recording references
and external VST processors remain for future work.

\section{Conclusion}
\label{sec:conclusion}

We introduced post-hoc FX registration for reference-guided effect transfer,
together with CounterFX-200 for exact-target evaluation. A lightweight head
maps frozen effect representations to executable candidates, which are rendered
and verified without query-time parameter optimization. RelFx ranks shared
candidates better than the two absolute encoders tested, while learned proposals
replace much of large-budget search with a small candidate set. Head@16 runs
21--24$\times$ faster than the 512-budget baselines under matched L20 timing
and processes a 10-s query in about 3.1~s on an eight-thread CPU. Listening
results further support $L_d$ as a perceptually meaningful measure of effect
matching. Overall, the combination of fast inference, accurate effect matching, and
executable outputs shows the potential of post-hoc registration for on-device
and production deployment.

\section{Compliance with Ethical Standards}
The authors' institution does not have a formal ethics review process for this
type of study. The listening study followed the principles of the Declaration
of Helsinki. All participants were adults, participated voluntarily, and
provided informed consent. Responses were collected anonymously.

\noindent\textbf{Funding and competing interests.}
The authors are employees of Tencent Music Entertainment, which supported this
work. No external funding was received, and the authors declare no other
competing interests.

\bibliographystyle{IEEEbib}
\bibliography{refs}

\end{document}